\documentclass[journal]{IEEEtran}
\pdfoutput=1
\usepackage{amsmath,amsfonts,amssymb}
\usepackage{array}
\usepackage{booktabs}
\usepackage[caption=false,font=footnotesize]{subfig}
\usepackage{stfloats}
\usepackage{graphicx}
\usepackage{cite}

\newcommand{\ist}{\hspace*{.3mm}}
\newcommand{\rmv}{\hspace*{-.3mm}}

\begin{document}

\title{Multipath-Based SLAM With Gated Cross-Base-Station Extrinsic Feedback}

\author{Zhibo Duan, Jiancun Fan, Yulin Fu, Shiyu Zhai, and Jie Luo\thanks{Zhibo Duan, Jiancun Fan, Yulin Fu, Shiyu Zhai, and Jie Luo are with the School of Information and Communications Engineering, Xi'an Jiaotong University, Xi'an 710049, China (Corresponding author: Jiancun Fan, e-mail: fanjc0114@gmail.com).}}

\maketitle

\begin{abstract}
Multipath-based simultaneous localization and mapping (SLAM) uses wireless multipath propagation to jointly estimate mobile agent states and virtual landmark positions, commonly via factor-graph belief propagation (BP) for joint estimation and data association (DA). However, existing BP methods typically use only the predicted agent state for per-base-station (BS) DA as well as landmark updates and birth before updating the agent state unidirectionally, neglecting extrinsic feedback along the loops formed by the agent node and per-BS subgraphs. Moreover, in sensor deployment, equipping both synchronized clocks and large antenna arrays incurs high hardware cost; adopting low-cost sensors with only one-dimensional (1-D) observations lowers measurement redundancy and further exposes this unidirectional scheduling limitation under dense clutter or agent maneuvers, causing DA ambiguity, lower landmark update and birth accuracy, and slower 1-D landmark convergence. We thus propose a gated cross-BS extrinsic feedback multipath SLAM algorithm that pools multi-BS spatial constraints at the central agent node and feeds back extrinsic messages to jointly improve DA and landmark updates and birth, while introducing convergence gating to truncate unstable feedback from unconverged new landmarks with large initial spatial uncertainty. Simulations show substantial reductions in localization and mapping errors.
\end{abstract}


\section{Introduction}
\label{sec:intro}

Multipath-based simultaneous localization and mapping (SLAM) exploits geometric relations between wireless multipath components (MPCs) and reflective surfaces (e.g., walls modeled as static mirror virtual landmarks of physical base stations (BSs)) to jointly localize a mobile agent and map its surroundings \cite{witrisal2016,leitinger2015}. Existing radio SLAM methods fall into three categories \cite{ge2025survey}: batch graph-optimization \cite{ge2025batch,duan2026}, random finite set (RFS) \cite{kim2020}, and factor-graph belief propagation (BP) \cite{leitinger2019}. Unlike batch methods with growing historical cost or RFS methods with high complexity under dense clutter, BP exploits conditional independence between potential features (PFs) and data association (DA) on a sparse factor graph, achieving good scalability and low complexity recursively \cite{leitinger2019,meyer2018}.

In multipath SLAM, mainstream factor-graph BP methods \cite{leitinger2019,leitinger2023,wielandner2023,li2026} typically use only predicted states per BS in parallel for DA (weighing local measurement-landmark matching and mutual exclusion) as well as landmark updates and birth, and then update the agent state unidirectionally without extrinsic feedback; \cite{wielandner2023} also notes that omitting extrinsic agent information is suboptimal. In this regard, we observe that on the factor graph, the unknown agent node sits at the center of a star-like topology, forming loops with per-BS subgraphs (Fig.~\ref{fig:factor_graph}); feeding back extrinsic agent messages along these loops plays a dual role: beyond local matching competition, it makes associations across landmarks and BSs impose mutually compatible spatial constraints on the same agent position, while applying multi-BS refined extrinsic agent messages to landmark updates and birth accelerates landmark convergence and improves subsequent localization and mapping accuracy. Under small prediction errors, low clutter, or multi-dimensional observations, unidirectional scheduling remains stable while saving computation, yet this simplification falters in demanding practical settings. Specifically, in sensor deployment, avoiding the high hardware cost and complexity of equipping both synchronized clocks and large antenna arrays motivates low-cost single-sensor setups with one-dimensional (1-D) observations (e.g., time of arrival (TOA) or angle of arrival (AOA)). Since a single 1-D measurement cannot determine agent position, low geometric redundancy and weak clutter resilience make localization and mapping reliant on joint multi-measurement constraints; under dense clutter or strong maneuvers (large prediction errors), unidirectional scheduling readily causes DA ambiguity and degrades landmark updates and birth, necessitating extrinsic feedback.

Several works have explored iterative message passing with extrinsic feedback, yet do not directly solve this problem. In related areas, multisensor multitarget tracking \cite{meyer2015} and prior-map multipath localization \cite{leitinger2016} derived cross-sensor or cross-BS extrinsic updates, yet their simulations executed only a single pass without utilizing extrinsic feedback; moreover, without online mapping of unknown environments, they involve neither same-BS landmark feedback and updates nor feedback instability from unconverged new landmarks in unknown 1-D maps. In multipath SLAM, \cite{mendrzik2019} introduces two-layer iterations between agent state nodes and the DA subgraph for single-BS mmWave systems, but for a different goal: it splits the high-dimensional agent state into separate nodes to curb sampling cost with few particles and iterates to coordinate them, whereas we keep an unsplit agent node in a star-like factor graph and use extrinsic feedback to jointly improve DA and landmark updates and birth via multi-landmark and multi-BS constraints. Nor does \cite{mendrzik2019} transfer directly here: it targets single-BS multi-dimensional observations, whereas wide 1-D feature distributions require dense particle sampling that makes its quadratic nested particle integration impractical; furthermore, as noted in \cite{meyer2018}, loopy BP iterations do not necessarily improve estimation, and in unknown 1-D maps, dispersed new landmarks under large prediction errors feed back unstable messages when ungated, impairing stability.

To address these issues, our main contributions are: (i) a cross-BS extrinsic feedback message passing method for multipath SLAM that keeps linear complexity in BS and particle counts while fusing same-BS and cross-BS landmark constraints at the central agent node to jointly improve DA and landmark updates and birth; and (ii) a landmark convergence gating rule for 1-D observations that screens out unconverged features with large initial spatial uncertainty on the feedback path to block unstable feedback, while retaining their state updates and final agent belief fusion for iterative stability.

\section{System Model and Problem Formulation}
\label{sec:system_model}

Consider a two-dimensional (2-D) scenario with a mobile agent moving along an unknown trajectory and $J$ physical BSs at known, fixed positions $\mathbf{a}_1^{(j)} \in \mathbb{R}^2$, $j \in \mathcal{J} \triangleq \{1,\dots,J\}$. Specular reflections of signals from BS $j$ at flat surfaces (e.g., walls) are modeled by static virtual landmarks at the mirror images of $\mathbf{a}_1^{(j)}$ \cite{leitinger2015,leitinger2019}. The number of visible virtual landmarks varies as the agent moves; physical BSs and virtual landmarks are collectively termed features (landmarks).

\subsection{State Space Model}
\label{subsec:state_space}

At time $n \in \{1,\dots,N\}$, the agent state is $\mathbf{x}_n \triangleq [\mathbf{p}_n^{\mathrm{T}}, \mathbf{v}_n^{\mathrm{T}}]^{\mathrm{T}} \in \mathbb{R}^4$, with position $\mathbf{p}_n \in \mathbb{R}^2$ and velocity $\mathbf{v}_n \in \mathbb{R}^2$. Per \cite{leitinger2019}, features of BS $j \in \mathcal{J}$ are modeled by PFs indexed by $k \in \mathcal{K}_n^{(j)} \triangleq \{1,\dots,K_n^{(j)}\}$ ($k = 1$ for physical BS $j$, $k \ge 2$ for virtual landmarks). The augmented state of PF $(j,k)$ is $\mathbf{y}_{k,n}^{(j)} \triangleq [\mathbf{a}_{k,n}^{(j)\mathrm{T}}, r_{k,n}^{(j)}]^{\mathrm{T}}$ \cite{meyer2018}, with position $\mathbf{a}_{k,n}^{(j)} \in \mathbb{R}^2$ and existence $r_{k,n}^{(j)} \in \{0,1\}$.

\subsection{Measurement Model}
\label{subsec:measurement_model}

We consider TOA range measurements (also applicable to AOA-only or multi-dimensional observations). At time $n$, channel estimation for BS $j$ yields $M_n^{(j)}$ range measurements $\mathbf{z}_n^{(j)} \triangleq [z_{1,n}^{(j)}, \dots, z_{M_n^{(j)},n}^{(j)}]^{\mathrm{T}}$, $m \in \mathcal{M}_n^{(j)} \triangleq \{1,\dots,M_n^{(j)}\}$, with $\mathbf{z}_n \triangleq [\mathbf{z}_n^{(1)\mathrm{T}}, \dots, \mathbf{z}_n^{(J)\mathrm{T}}]^{\mathrm{T}}$ and $\mathbf{m}_n \triangleq [M_n^{(1)}, \dots, M_n^{(J)}]^{\mathrm{T}}$. A measurement $z_{m,n}^{(j)}$ from landmark $(j,k)$ obeys
\begin{equation}
z_{m,n}^{(j)} = \big\|\mathbf{p}_n - \mathbf{a}_{k,n}^{(j)}\big\| + \nu_{m,n}^{(j)},
\label{eq:toa_meas}
\end{equation}
with independent noises $\nu_{m,n}^{(j)} \sim \mathcal{N}(0, \sigma_{m,n}^{(j)2})$ defining $f(z_{m,n}^{(j)} | \mathbf{x}_n, \mathbf{a}_{k,n}^{(j)})$. Detection probability is $P_{\mathrm{d}}^{(j)}$; false alarm (FA) and new-landmark counts are Poisson with means $\mu_{\mathrm{FA}}^{(j)}$, $\mu_{\mathrm{n},n}^{(j)}$ and i.i.d. PDFs $f_{\mathrm{FA}}(z_{m,n}^{(j)})$, $f_{\mathrm{n},n}(\breve{\mathbf{a}}_{m,n}^{(j)} | \mathbf{x}_n)$ \cite{leitinger2019}.

\subsection{State Transition Model}
\label{subsec:transition}

At time $n$, each PF is either a \emph{legacy PF} established at a prior step or a \emph{new PF} initialized per measurement \cite{leitinger2019}. Their augmented states at BS $j$ are $\tilde{\mathbf{y}}_{k,n}^{(j)} \triangleq [\tilde{\mathbf{a}}_{k,n}^{(j)\mathrm{T}}, \tilde{r}_{k,n}^{(j)}]^{\mathrm{T}}$, $k \in \mathcal{K}_{n-1}^{(j)}$ and $\breve{\mathbf{y}}_{m,n}^{(j)} \triangleq [\breve{\mathbf{a}}_{m,n}^{(j)\mathrm{T}}, \breve{r}_{m,n}^{(j)}]^{\mathrm{T}}$, $m \in \mathcal{M}_n^{(j)}$, giving $M_n^{(j)}$ new PFs. Independent Markovian evolution of $\mathbf{x}_n$ and $\tilde{\mathbf{y}}_{k,n}^{(j)}$ yields
\begin{align}
\hspace{-3mm}f(\!\mathbf{x}_n\rmv,\rmv \tilde{\mathbf{y}}_n | \mathbf{x}_{n-1}\rmv,\rmv \mathbf{y}_{n-1}\!) &\!=\! f(\!\mathbf{x}_n | \mathbf{x}_{n-1}\!) \prod_{j=1}^{J} \prod_{k=1}^{\makebox[10pt]{$\scriptstyle K_{n-1}^{(j)}$}}\!\! f(\tilde{\mathbf{y}}_{k\!,n}^{(j)} | \mathbf{y}_{k\!,n-1}^{(j)}\!),\!\!
\label{eq:state_transition}
\end{align}
where $f(\mathbf{x}_n \mid \mathbf{x}_{n-1})$ and $f(\tilde{\mathbf{y}}_{k,n}^{(j)} \mid \mathbf{y}_{k,n-1}^{(j)})$ are transition PDFs of the agent and legacy PF $(j,k)$; the latter uses survival probability $P_{\mathrm{s}}$ and transition PDF $f(\tilde{\mathbf{a}}_{k,n}^{(j)} \mid \mathbf{a}_{k,n-1}^{(j)})$ \cite{leitinger2019}. Combining them updates $\mathcal{K}_n^{(j)} = \mathcal{K}_{n-1}^{(j)} \cup \mathcal{M}_n^{(j)}$ (reindexed) and $K_n^{(j)} = K_{n-1}^{(j)} + M_n^{(j)}$ \cite{leitinger2019}.

\subsection{Data Association Model}
\label{subsec:da_model}

Following \cite{leitinger2019,meyer2018}, associations between measurements $m \in \mathcal{M}_n^{(j)}$ and legacy PFs $k \in \mathcal{K}_{n-1}^{(j)}$ at BS $j \in \mathcal{J}$ use two random DA vectors: 1) the feature-oriented vector $\mathbf{c}_n^{(j)} \triangleq [c_{1,n}^{(j)}, \dots, c_{K_{n-1}^{(j)},n}^{(j)}]^{\mathrm{T}}$, where $c_{k,n}^{(j)} \triangleq m \in \mathcal{M}_n^{(j)}$ if legacy PF $k$ generates $z_{m,n}^{(j)}$ and $0$ otherwise; and 2) the measurement-oriented vector $\mathbf{b}_n^{(j)} \triangleq [b_{1,n}^{(j)}, \dots, b_{M_n^{(j)},n}^{(j)}]^{\mathrm{T}}$, where $b_{m,n}^{(j)} \triangleq k \in \mathcal{K}_{n-1}^{(j)}$ if $z_{m,n}^{(j)}$ is from legacy PF $k$ and $0$ otherwise. One-to-one association yields the exclusion factor
\vspace{-2pt}
\begin{equation}
\Psi\big(\mathbf{c}_n^{(j)}\rmv, \mathbf{b}_n^{(j)}\big) \triangleq \prod_{k=1}^{K_{n-1}^{(j)}} \prod_{m=1}^{M_n^{(j)}} \!\psi\big(c_{k,n}^{(j)}, b_{m,n}^{(j)}\big),
\label{eq:exclusion_psi}
\end{equation}
\vspace{-3pt}
where $\psi(c_{k,n}^{(j)}, b_{m,n}^{(j)}) = 0$ if $(c_{k,n}^{(j)} = m, b_{m,n}^{(j)} \neq k)$ or $(b_{m,n}^{(j)} = k, c_{k,n}^{(j)} \neq m)$, and $1$ otherwise.

\subsection{Joint Posterior Distribution}
\label{subsec:joint_posterior}

By Bayes' rule and conditional independence \cite{leitinger2019,meyer2018}, the joint posterior PDF factorizes as
\vspace{-2pt}
\begin{align}
&f(\mathbf{x}_{1:n}, \mathbf{y}_{1:n}, \mathbf{c}_{1:n}, \mathbf{b}_{1:n}, \mathbf{m}_{1:n} \mid \mathbf{z}_{1:n}) \nonumber \\[-1.5pt]
&\propto f(\mathbf{x}_1)\! \prod_{j=1}^{J} \prod_{m=1}^{M_1^{(j)}}\! h\big(\mathbf{x}_1, \breve{\mathbf{y}}_{m,1}^{(j)}, b_{m,1}^{(j)}; \mathbf{z}_1^{(j)}\big) \nonumber \\[-1.5pt]
&\hspace{2.5mm}\times \prod_{n'=2}^{n} f(\mathbf{x}_{n'} | \mathbf{x}_{n'-1}) \prod_{j=1}^{J} \Psi\big(\mathbf{c}_{n'}^{(j)}, \mathbf{b}_{n'}^{(j)}\big) \nonumber \\[-1.5pt]
&\hspace{2.5mm}\times \Bigg(\!\prod_{k=1}^{K_{n'-1}^{(j)}}\!\! f\big(\tilde{\mathbf{y}}_{k,n'}^{(j)} | \mathbf{y}_{k,n'-1}^{(j)}\big)\, g\big(\mathbf{x}_{n'}, \tilde{\mathbf{y}}_{k,n'}^{(j)}, c_{k,n'}^{(j)}; \mathbf{z}_{n'}^{(j)}\big)\!\Bigg) \nonumber \\[-1.5pt]
&\hspace{2.5mm}\times \prod_{m=1}^{M_{n'}^{(j)}}\! h\big(\mathbf{x}_{n'}, \breve{\mathbf{y}}_{m,n'}^{(j)}, b_{m,n'}^{(j)}; \mathbf{z}_{n'}^{(j)}\big).
\label{eq:joint_posterior}
\end{align}
\vspace{-3pt}
For $\tilde{r}_{k,n}^{(j)} \!=\! 1$, $g(\mathbf{x}_n,\allowbreak \tilde{\mathbf{y}}_{k,n}^{(j)},\allowbreak c_{k,n}^{(j)};\allowbreak \mathbf{z}_n^{(j)}) =\allowbreak g(\mathbf{x}_n,\allowbreak \tilde{\mathbf{a}}_{k,n}^{(j)},\allowbreak \tilde{r}_{k,n}^{(j)},\allowbreak c_{k,n}^{(j)};\allowbreak \mathbf{z}_n^{(j)})$ is
\vspace{-2pt}
\begin{align}
\hspace{-4mm}g(\!\mathbf{x}_n\rmv,\tilde{\mathbf{a}}_{k\!,n}^{(j)},1\rmv,c_{k\!,n}^{(j)};\mathbf{z}_n^{(j)}\!) \!\triangleq\!\! \left\{\!\begin{array}{@{}l@{\hspace{2pt}}l@{}}
\frac{P_{\mathrm{d}}^{(j)}\! f(z_{m,n}^{(j)}\!|\mathbf{x}_n\rmv,\tilde{\mathbf{a}}_{k,n}^{(j)})}{\mu_{\mathrm{FA}}^{(j)} f_{\mathrm{FA}}(z_{m,n}^{(j)})}, & c_{k\!,n}^{(j)} \!\!=\!\! m \!\in\! \mathcal{M}_n^{(j)}\!\!, \\[3pt]
1 - P_{\mathrm{d}}^{(j)}, & c_{k\!,n}^{(j)} \!\!=\!\! 0,
\end{array}\right.\!\!\!\!
\label{eq:g_factor}
\end{align}
\vspace{-1pt}
and $g(\mathbf{x}_n, \tilde{\mathbf{a}}_{k,n}^{(j)}, 0, c_{k,n}^{(j)}; \mathbf{z}_n^{(j)}) = \mathbb{I}(c_{k,n}^{(j)} = 0)$, with indicator $\mathbb{I}(\cdot)$. For $\breve{r}_{m,n}^{(j)} \!=\! 1$, $h(\mathbf{x}_n,\allowbreak \breve{\mathbf{y}}_{m,n}^{(j)},\allowbreak b_{m,n}^{(j)};\allowbreak \mathbf{z}_n^{(j)}) =\allowbreak h(\mathbf{x}_n,\allowbreak \breve{\mathbf{a}}_{m,n}^{(j)},\allowbreak \breve{r}_{m,n}^{(j)},\allowbreak b_{m,n}^{(j)};\allowbreak \mathbf{z}_n^{(j)})$ is
\vspace{-2pt}
\begin{align}
&h(\mathbf{x}_n, \breve{\mathbf{a}}_{m,n}^{(j)}, 1, b_{m,n}^{(j)}; \mathbf{z}_n^{(j)}) \nonumber \\[-2.5pt]
&\triangleq\! \left\{\!\begin{array}{@{}l@{\hspace{3pt}}l@{}}
\frac{\mu_{\mathrm{n},n}^{(j)} f_{\mathrm{n},n}(\breve{\mathbf{a}}_{m,n}^{(j)}\!|\mathbf{x}_n)\! f(z_{m,n}^{(j)}\!|\mathbf{x}_n,\!\breve{\mathbf{a}}_{m,n}^{(j)})}{\mu_{\mathrm{FA}}^{(j)} f_{\mathrm{FA}}(z_{m,n}^{(j)})}, & b_{m,n}^{(j)} \!=\! 0, \\[3pt]
0, & b_{m,n}^{(j)} \!\in\! \mathcal{K}_{n-1}^{(j)},
\end{array}\right.
\label{eq:h_factor}
\end{align}
\vspace{-3pt}
and $h(\mathbf{x}_n, \breve{\mathbf{a}}_{m,n}^{(j)}, 0, b_{m,n}^{(j)}; \mathbf{z}_n^{(j)}) = f_{\mathrm{D}}(\breve{\mathbf{a}}_{m,n}^{(j)})$, where $f_{\mathrm{D}}(\cdot)$ is the dummy PDF for nonexistent PFs \cite{leitinger2019}. In \eqref{eq:joint_posterior}, $\mathbf{x}_{n'}$ enters $g(\cdot)$ and $h(\cdot)$ across all BSs $j \in \mathcal{J}$, forming a loopy factor graph centered at $\mathbf{x}_{n'}$ with all BS DA subgraphs.

\section{Message Passing Algorithm}
\label{sec:algorithm}

\begin{figure}[!t]
\centering
\includegraphics[width=0.93\columnwidth]{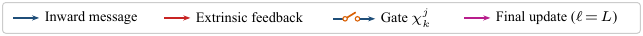}\\[1.5pt]
\includegraphics[width=0.93\columnwidth]{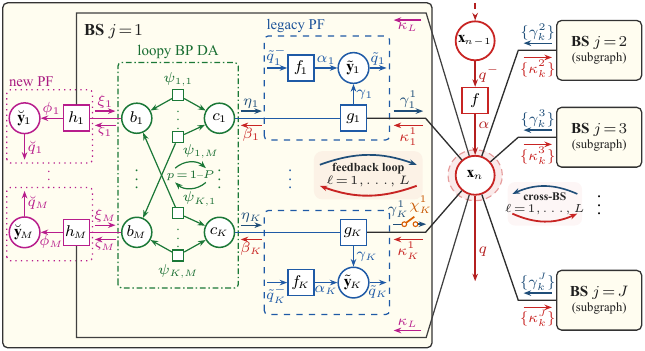}
\vspace{-3pt}
\caption{Factor graph and cross-BS iterative message passing around $\mathbf{x}_n$ (BS $j=1$ expanded; BSs $j=2,\dots,J$ compact). Time, iteration $\ell$, and BS superscript $(j)$ are omitted ($\gamma_k^j, \kappa_k^j$, and feedback gate $\chi_k^j$ retain $j$); $q^-, \tilde{q}_k^-$ are time-$(n\!-\!1)$ beliefs (full definitions in Sections II--III).}
\label{fig:factor_graph}
\vspace{-10pt}
\end{figure}

Since direct marginalization of \eqref{eq:joint_posterior} is infeasible, loopy BP is run on the factor graph in Fig.~\ref{fig:factor_graph} to approximate marginal posterior PDFs of agent and PF states \cite{leitinger2019}. Unlike \cite{leitinger2019}, which runs one pass between $\mathbf{x}_n$ and per-BS subgraphs, we perform $L$ iterations between $\mathbf{x}_n$ and all BS subgraphs at time $n$.

\subsection{Prediction}
\label{subsec:prediction}

The agent prediction message is
\begin{equation}
\alpha(\mathbf{x}_n) =\rmv \int \rmv f(\mathbf{x}_n | \mathbf{x}_{n-1})\ist q(\mathbf{x}_{n-1})\ist \mathrm{d}\mathbf{x}_{n-1},
\label{eq:pred_agent}
\end{equation}
and for legacy PF $k \in \mathcal{K}_{n-1}^{(j)}$, $j \in \mathcal{J}$, $\tilde{r}_{k,n}^{(j)} \in \{1,0\}$ \cite{leitinger2019}
\begin{align}
\hspace{-2mm}\alpha_k(\tilde{\mathbf{a}}_{k,n}^{(j)}, 1)
&=\! P_{\mathrm{s}}\! \int\! f(\tilde{\mathbf{a}}_{k,n}^{(j)} | \mathbf{a}_{k,n-1}^{(j)})\ist \tilde{q}(\mathbf{a}_{k,n-1}^{(j)}, 1)\ist \mathrm{d}\mathbf{a}_{k,n-1}^{(j)},
\label{eq:pred_pf_r1} \\
\hspace{-2mm}\alpha_{k,n}^{(j)}
&=\! (1 \!-\! P_{\mathrm{s}})\! \int\! \tilde{q}(\mathbf{a}_{k,n-1}^{(j)}, 1)\ist \mathrm{d}\mathbf{a}_{k,n-1}^{(j)} + \tilde{q}_{k,n-1}^{(j)},
\label{eq:pred_pf_r0}
\end{align}
using $q(\mathbf{x}_{n-1})$, $\tilde{q}(\mathbf{a}_{k,n-1}^{(j)}\!, r_{k,n-1}^{(j)})$, $\alpha_{k,n}^{(j)} \!\triangleq\! \int\! \alpha_k(\tilde{\mathbf{a}}_{k,n}^{(j)}\!, 0)\mathrm{d}\tilde{\mathbf{a}}_{k,n}^{(j)}$, and $\tilde{q}_{k,n-1}^{(j)} \!\triangleq\! \int\! \tilde{q}(\mathbf{a}_{k,n-1}^{(j)}\!, 0)\mathrm{d}\mathbf{a}_{k,n-1}^{(j)}$.

\subsection{Cross-BS Iterative Message Passing}
\label{subsec:iterative_mp}

For all $j \in \mathcal{J}$, $k \in \mathcal{K}_{n-1}^{(j)}$, and $m \in \mathcal{M}_n^{(j)}$, Steps 1)--3) run over iterations $\ell = 1,\dots,L$, followed by Step 4) at $\ell = L$:

\subsubsection{Measurement Evaluation}
Let $\kappa_{k,\ell}^{(j)}(\mathbf{x}_n)$ be the message from $\mathbf{x}_n$ to $g(\mathbf{x}_n, \tilde{\mathbf{y}}_{k,n}^{(j)}, c_{k,n}^{(j)}; \mathbf{z}_n^{(j)})$ ($\kappa_{k,1}^{(j)}(\mathbf{x}_n) = \alpha(\mathbf{x}_n)$); for legacy PF $k \in \mathcal{K}_{n-1}^{(j)}$, $\beta_{\ell}(c_{k,n}^{(j)})$ is
\vspace{-2pt}
\begin{align}
\hspace{-1.5mm}\beta_{\ell}(c_{k,n}^{(j)})
&=\! \int\!\!\!\int\! \alpha_k(\tilde{\mathbf{a}}_{k,n}^{(j)}, 1)\ist \kappa_{k,\ell}^{(j)}(\mathbf{x}_n)\ist g(\mathbf{x}_n, \tilde{\mathbf{a}}_{k,n}^{(j)}, 1, c_{k,n}^{(j)}; \mathbf{z}_n^{(j)}) \nonumber \\[-2.5pt]
&\hspace{3.5mm}\times \mathrm{d}\mathbf{x}_n\ist \mathrm{d}\tilde{\mathbf{a}}_{k,n}^{(j)} + \mathbb{I}(c_{k,n}^{(j)} \!=\! 0)\ist \alpha_{k,n}^{(j)}.
\label{eq:meas_eval_legacy}
\end{align}
\vspace{-3pt}

Following \cite{leitinger2019,wielandner2023,mendrzik2019}, new PFs do not pass messages to $\mathbf{x}_n$ due to large initial uncertainty; for new PF $m \in \mathcal{M}_n^{(j)}$, $\xi(b_{m,n}^{(j)})$ is computed via \eqref{eq:h_factor} and $\alpha(\mathbf{x}_n)$ \cite{leitinger2019} and fixed over $\ell$ ($\xi(b_{m,n}^{(j)}) = 1$ for $b_{m,n}^{(j)} \in \mathcal{K}_{n-1}^{(j)}$).

\subsubsection{Iterative Data Association}
From $\beta_{\ell}(c_{k,n}^{(j)})$ and $\xi(b_{m,n}^{(j)})$, each BS $j \in \mathcal{J}$ runs $P$ loopy BP iterations on $\Psi(\mathbf{c}_n^{(j)}, \mathbf{b}_n^{(j)})$ \cite{leitinger2019,williams2014} to obtain $\eta_{\ell}(c_{k,n}^{(j)})$ and $\varsigma_{\ell}(b_{m,n}^{(j)})$.

\subsubsection{Agent Message Update}
From $\eta_{\ell}(c_{k,n}^{(j)})$, $\alpha_k(\tilde{\mathbf{a}}_{k,n}^{(j)}, 1)$, and $\alpha_{k,n}^{(j)}$, the message $\gamma_{k,\ell}^{(j)}(\mathbf{x}_n)$ from factor node $g(\cdot)$ to $\mathbf{x}_n$ is
\vspace{-2pt}
\begin{align}
\hspace{-2mm}\gamma_{k,\ell}^{(j)}(\mathbf{x}_n)
&=\! \sum_{c_{k,n}^{(j)}=0}^{M_n^{(j)}}\!\! \eta_{\ell}(c_{k,n}^{(j)})\rmv \int\! g(\mathbf{x}_n, \tilde{\mathbf{a}}_{k,n}^{(j)}, 1, c_{k,n}^{(j)}; \mathbf{z}_n^{(j)}) \nonumber \\[-3pt]
&\hspace{3mm}\times \alpha_k(\tilde{\mathbf{a}}_{k,n}^{(j)}, 1)\ist \mathrm{d}\tilde{\mathbf{a}}_{k,n}^{(j)} + \eta_{\ell}(c_{k,n}^{(j)} \!=\! 0)\ist \alpha_{k,n}^{(j)}.
\label{eq:upward_gamma}
\end{align}
\vspace{-3pt}

For $\ell < L$, by the local sum-product rule at $\mathbf{x}_n$, the extrinsic message passed back to $g(\cdot)$ for iteration $\ell + 1$ is
\vspace{-2pt}
\begin{align}
\hspace{-2.5mm}\kappa_{k,\ell+1}^{(j)}(\mathbf{x}_n) &\!\propto\! \alpha(\mathbf{x}_n)\! \prod_{k' \neq k}\! \gamma_{k'\!,\ell}^{(j)}(\mathbf{x}_n)\! \prod_{j' \neq j}\, \prod_{k'=1}^{\makebox[10pt]{$\scriptstyle K_{n-1}^{(j')}$}}\!\! \gamma_{k'\!,\ell}^{(j')}(\mathbf{x}_n),\!\!
\label{eq:cavity_dist}
\end{align}
\vspace{-3pt}
where $k' \in \mathcal{K}_{n-1}^{(j)} \setminus \{k\}$, $j' \in \mathcal{J} \setminus \{j\}$, and $\kappa_{k,\ell+1}^{(j)}(\mathbf{x}_n)$ is normalized to integrate to unity.

\subsubsection{Feature Measurement Update}
At $\ell = L$, reusing $\kappa_{k,L}^{(j)}(\mathbf{x}_n)$ gives legacy PF $k \in \mathcal{K}_{n-1}^{(j)}$ updates
\vspace{-2pt}
\begin{align}
\gamma(\tilde{\mathbf{a}}_{k,n}^{(j)}, 1)
&=\! \sum_{c_{k,n}^{(j)}=0}^{M_n^{(j)}}\!\! \eta_{L}(c_{k,n}^{(j)})\rmv \int\! g(\mathbf{x}_n, \tilde{\mathbf{a}}_{k,n}^{(j)}, 1, c_{k,n}^{(j)}; \mathbf{z}_n^{(j)}) \nonumber \\[-3pt]
&\hspace{4mm}\times \kappa_{k,L}^{(j)}(\mathbf{x}_n)\ist \mathrm{d}\mathbf{x}_n,
\label{eq:legacy_update_msg} \\[-1pt]
\gamma_{k,n}^{(j)}
&\triangleq \gamma(\tilde{\mathbf{a}}_{k,n}^{(j)}, 0) = \eta_{L}(c_{k,n}^{(j)} \!=\! 0).
\label{eq:legacy_update_r0}
\end{align}
\vspace{-3pt}

For new PFs $m \in \mathcal{M}_n^{(j)}$, passing the normalized message $\kappa_{L}(\mathbf{x}_n) \propto \alpha(\mathbf{x}_n) \prod_{j'=1}^{J} \prod_{k'=1}^{K_{n-1}^{(j')}} \gamma_{k',L}^{(j')}(\mathbf{x}_n)$ to $h(\cdot)$ yields
\vspace{-2pt}
\begin{gather}
\hspace{-3.5mm}\phi(\!\breve{\mathbf{a}}_{m\!,n}^{(j)},1\!)
\!=\!\varsigma_{L}(\!b_{m\!,n}^{(j)}\!\!=\!0\!)\!\!\int\!\! h(\!\mathbf{x}_n\rmv,\breve{\mathbf{a}}_{m\!,n}^{(j)},1\rmv,0\rmv;\mathbf{z}_n^{(j)}\!)\kappa_{L}(\!\mathbf{x}_n\!)\,\mathrm{d}\mathbf{x}_n,\!\!\!\!\!
\label{eq:new_update_msg} \\[-1pt]
\phi_{m,n}^{(j)}
\triangleq \phi(\breve{\mathbf{a}}_{m,n}^{(j)},0) =\rmv \sum_{b_{m,n}^{(j)}=0}^{K_{n-1}^{(j)}}\!\! \varsigma_{L}(b_{m,n}^{(j)}).
\label{eq:new_update_r0}
\end{gather}
\vspace{-3pt}
Unlike BP-SLAM \cite{leitinger2019} using only $\alpha(\mathbf{x}_n)$, \eqref{eq:legacy_update_msg} and \eqref{eq:new_update_msg} perform landmark updates and birth via multi-BS refined $\kappa_{k,L}^{(j)}(\mathbf{x}_n)$ and $\kappa_{L}(\mathbf{x}_n)$, accelerating 1-D landmark convergence and improving mapping accuracy.

\subsection{Landmark Convergence Gating}
\label{subsec:gating}

\begin{figure*}[!t]
\centering
\subfloat[]{\includegraphics[width=0.288\textwidth]{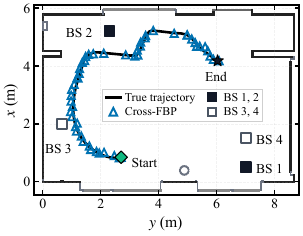}\label{fig:trajectory}}\hfill
\subfloat[]{\includegraphics[width=0.292\textwidth]{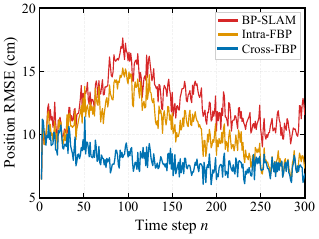}\label{fig:framewise_rmse}}\hfill
\subfloat[]{\includegraphics[width=0.292\textwidth]{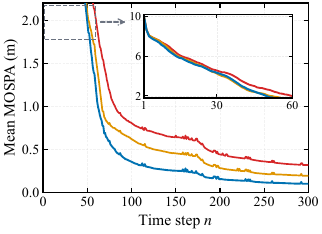}\label{fig:framewise_mospa}}
\vspace{-3pt}
\caption{Simulation scenario and estimation performance for $J = 2$ (non-diverged runs): (a) indoor floor plan, BS layout, and estimated Cross-FBP trajectory; (b) framewise agent position RMSE; and (c) framewise virtual-landmark mean MOSPA (inset: $n \in [1, 60]$).}
\label{fig:j2_perf}
\vspace{-10pt}
\end{figure*}

\begin{table*}[!b]
\caption{Performance Comparison Across Different Numbers of Physical Base Stations (Non-Diverged Runs)}
\label{tab:multibs}
\centering
\footnotesize
\vspace{-4pt}
\setlength{\tabcolsep}{14pt}
\setlength{\aboverulesep}{1.2pt}
\setlength{\belowrulesep}{1.2pt}
\renewcommand{\arraystretch}{0.96}
\begin{tabular}{l ccc}
\toprule
Method & Position RMSE (cm), $J = 2\,/\,3\,/\,4$ & Mean MOSPA (m), $J = 2\,/\,3\,/\,4$ & Runtime (ms), $J = 2\,/\,3\,/\,4$ \\
\midrule
BP-SLAM \cite{leitinger2019} & $12.23\,/\,10.70\,/\,\phantom{0}9.48$ & $1.435\,/\,1.345\,/\,1.169$ & $116.6\,/\,168.7\,/\,221.0$ \\
Intra-FBP            & $10.41\,/\,\phantom{0}9.07\,/\,\phantom{0}8.27$ & $1.216\,/\,1.180\,/\,1.050$ & $264.9\,/\,384.1\,/\,516.7$ \\
Cross-FBP            & $\mathbf{\phantom{0}7.95}\,/\,\mathbf{\phantom{0}6.61}\,/\,\mathbf{\phantom{0}5.67}$ & $\mathbf{1.068}\,/\,\mathbf{0.999}\,/\,\mathbf{0.896}$ & $259.8\,/\,375.2\,/\,502.0$ \\
\bottomrule
\end{tabular}
\end{table*}

Unlike multi-dimensional observations that localize a landmark in one step, 1-D TOA observations lack angular constraints: new landmarks follow a wide annulus and require multi-step motion parallax to converge. Before convergence, finite particles cover this annulus sparsely, rendering messages to $\mathbf{x}_n$ unstable; under large prediction errors or dense clutter, feeding them back biases extrinsic agent messages and propagates DA errors, motivating landmark convergence gating.

Let $\tilde{\boldsymbol{\Sigma}}_{k,n}^{(j)}$ denote the covariance matrix of the normalized spatial prediction distribution of legacy PF $(j,k)$, and define its position spread and gating indicator as
\begin{equation}
\sigma_{k,n}^{(j)} = \sqrt{\mathrm{tr}\!\big(\tilde{\boldsymbol{\Sigma}}_{k,n}^{(j)}\big)}, \quad \chi_{k,n}^{(j)} = \mathbb{I}\!\big(\sigma_{k,n}^{(j)} \le \sigma_{\mathrm{th}}\big),
\label{eq:gate_indicator}
\end{equation}
where $\sigma_{\mathrm{th}}$ is a preset threshold. Accordingly, $\kappa_{k,\ell+1}^{(j)}(\mathbf{x}_n)$ in \eqref{eq:cavity_dist} and $\kappa_{L}(\mathbf{x}_n)$ are modified as
\vspace{-2pt}
\begin{align}
\hspace{-4mm}\kappa_{k,\ell+1}^{(j)}(\!\mathbf{x}_n\!)
&\!\propto\! \alpha(\!\mathbf{x}_n\!)\!\! \prod_{k' \neq k}\!\! [\gamma_{k'\!,\ell}^{(j)}(\!\mathbf{x}_n\!)]^{\chi_{k'\!,n}^{(j)}}\!\!\! \prod_{j' \neq j}\mkern1mu \prod_{k'=1}^{\makebox[6pt]{$\scriptstyle K_{n-1}^{(j')}$}}\!\! [\gamma_{k'\!,\ell}^{(j')}(\!\mathbf{x}_n\!)]^{\chi_{k'\!,n}^{(j')}}\!,\!\!\!\!\!
\label{eq:gated_cavity} \\[-3pt]
\hspace{-4mm}\kappa_{L}(\!\mathbf{x}_n\!)
&\!\propto\! \alpha(\!\mathbf{x}_n\!) \prod_{j'=1}^{J} \prod_{k'=1}^{K_{n-1}^{(j')}}\! [\gamma_{k'\!,L}^{(j')}(\!\mathbf{x}_n\!)]^{\chi_{k'\!,n}^{(j')}},
\label{eq:gated_new}
\end{align}
\vspace{-1pt}
excluding $\chi_{k',n}^{(j')} = 0$ from normalized feedback while keeping all features in the final agent belief once $\eta_L$ stabilizes, so valid observations from newly detected landmarks are retained. This blocks unconverged features from biasing feedback while letting them use converged-landmark feedback in \eqref{eq:legacy_update_msg} to converge faster. Moreover, if fewer than two other legacy PFs satisfy $\chi_{k',n}^{(j')} = 1$ with active measurement likelihood at time $n$ (e.g., before virtual landmarks converge), screening out all unconverged features would leave feedback without multi-directional range constraints (or reduce it to $\alpha(\mathbf{x}_n)$); hence, unconverged features are retained when computing $\kappa_{k,\ell+1}^{(j)}(\mathbf{x}_n)$ (setting $\chi_{k',n}^{(j')} = 1$).

\subsection{Belief Calculation}
\label{subsec:beliefs}

From these messages, beliefs approximating the marginal posterior PDFs are obtained \cite{leitinger2019}; for the agent,
\vspace{-2pt}
\begin{equation}
q(\mathbf{x}_n) \propto \alpha(\mathbf{x}_n) \prod_{j=1}^{J} \prod_{k \in \mathcal{K}_{n-1}^{(j)}}\!\! \gamma_{k,L}^{(j)}(\mathbf{x}_n).
\label{eq:belief_agent}
\end{equation}
\vspace{-3pt}
The beliefs for legacy and new PFs are given by $\tilde{q}(\tilde{\mathbf{a}}_{k,n}^{(j)}, 1) \propto \alpha_k(\tilde{\mathbf{a}}_{k,n}^{(j)}, 1)\allowbreak\gamma(\tilde{\mathbf{a}}_{k,n}^{(j)}, 1)$, $\tilde{q}_{k,n}^{(j)} \triangleq \tilde{q}(\tilde{\mathbf{a}}_{k,n}^{(j)}, 0) \propto \alpha_{k,n}^{(j)}\gamma_{k,n}^{(j)}$ and $\breve{q}(\breve{\mathbf{a}}_{m,n}^{(j)}, 1) \propto \phi(\breve{\mathbf{a}}_{m,n}^{(j)}, 1)$, $\breve{q}_{m,n}^{(j)} \triangleq \breve{q}(\breve{\mathbf{a}}_{m,n}^{(j)}, 0) \propto \phi_{m,n}^{(j)}$, respectively. After reindexing all legacy and new PFs into $\mathcal{K}_n^{(j)}$, PFs with posterior existence probabilities below pruning threshold $P_{\mathrm{prun}}$ are discarded, and minimum mean-square error (MMSE) estimation is applied to obtain the agent state estimate and the position estimates of landmarks whose posterior existence probabilities exceed threshold $P_{\mathrm{det}}$ \cite{leitinger2019}.

\subsection{Particle-Based Implementation}
\label{subsec:particle_complexity}

We adopt a stacked-state sequential Monte Carlo (particle-based) implementation \cite{leitinger2019,meyer2016}, representing the beliefs of the mobile agent and each PF with $N_{\mathrm{p}}$ particles. Let $K$ and $M$ be the mean legacy PF and measurement counts per BS, and $P$ the DA BP iteration count. By precomputing the product of all incoming messages at $\mathbf{x}_n$ and dividing out the corresponding factor, extrinsic message construction and gating require $\mathcal{O}(J K N_{\mathrm{p}})$ operations. Compared with BP-SLAM \cite{leitinger2019} (DA $\mathcal{O}(J K M P)$ and particle update $\mathcal{O}(J K M N_{\mathrm{p}})$), the proposed $L$-iteration algorithm requires $\mathcal{O}(L J K M P)$ and $\mathcal{O}(L J K M N_{\mathrm{p}})$, scaling linearly in $J$ and $N_{\mathrm{p}}$.

\section{Simulation Results}
\label{sec:results}

We evaluate performance in the 2-D indoor scenario of Fig.~\ref{fig:trajectory} with up to four BSs (BS~1--BS~4) at $[0.5, 7]^{\mathrm{T}}$, $[5.2, 2.3]^{\mathrm{T}}$, $[2, 0.65]^{\mathrm{T}}$, and $[1.5, 7]^{\mathrm{T}}\,\text{m}$. The agent follows the curved trajectory in Fig.~\ref{fig:trajectory} with acceleration/deceleration and sharp turns (peak acceleration $2.5\,\text{m/s}^2$) over $N = 300$ steps ($\Delta T = 0.2\,\text{s}$). Prediction uses a near-constant-velocity (NCV) model \cite{barshalom2001} with driving acceleration variance $9.375\,\text{m}^2/\text{s}^4$. Range and likelihood standard deviations are $\sigma_{m,n}^{(j)} = 0.1\,\text{m}$ and $\sigma_m = 0.15\,\text{m}$; $P_{\mathrm{d}} = 0.95$, $\mu_{\mathrm{FA}} = 5$ (uniform on $[0, 30]\,\text{m}$); legacy PFs use $P_{\mathrm{s}} = 0.999$ and $\sigma_a = 10^{-2}\,\text{m}$; new PFs use a uniform prior over the region of interest with $\mu_{\mathrm{n},1} = 6$ and $\mu_{\mathrm{n},n} = 10^{-4}$; $P_{\mathrm{prun}} = 10^{-4}$ and $P_{\mathrm{det}} = 0.5$. With inner DA BP threshold $10^{-6}$ and $N_{\mathrm{p}} = 50000$ particles (initialized uniformly near the true state) over $50$ single-core MATLAB Monte Carlo runs, we compare \emph{BP-SLAM} \cite{leitinger2019} ($L = 1$) with two modes of our gated feedback method ($L = 2$, $\sigma_{\mathrm{th}} = 0.5\,\text{m}$): single-BS feedback (\emph{Intra-FBP}, using same-BS features only in \eqref{eq:gated_cavity}) and cross-BS feedback (\emph{Cross-FBP}, pooling features across all BSs in \eqref{eq:gated_cavity}).

\begin{figure}[!t]
\centering
\subfloat[]{\includegraphics[width=0.46\columnwidth]{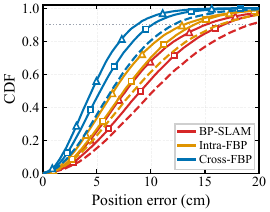}\label{fig:cdf_pos}}\hfill
\subfloat[]{\includegraphics[width=0.46\columnwidth]{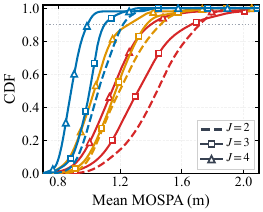}\label{fig:cdf_mospa}}
\vspace{-3pt}
\caption{Error CDFs for $J \in \{2, 3, 4\}$ BSs (colors: methods; line styles: $J$): (a) agent position error; (b) virtual-landmark mean MOSPA.}
\label{fig:cdf}
\vspace{-10pt}
\end{figure}

Metrics are agent position root-mean-square error (RMSE) and virtual-landmark mean optimal subpattern assignment (MOSPA) error ($c = 10\,\text{m}$, $p = 1$) \cite{schuhmacher2008}. Divergence is declared if trajectory RMSE exceeds $40\,\text{cm}$: over $50$ runs, BP-SLAM diverges once at $J = 2$ (lowest 1-D redundancy, causing misassociation under sharp-turn prediction bias), whereas our methods and $J > 2$ show zero divergence; results below use non-diverged runs.

For $J = 2$ localization (Figs.~\ref{fig:trajectory} and~\ref{fig:framewise_rmse}), Cross-FBP closely tracks the true trajectory in Fig.~\ref{fig:trajectory}. In Fig.~\ref{fig:framewise_rmse}, Intra-FBP lowers position RMSE from $12.23\,\text{cm}$ (BP-SLAM) to $10.41\,\text{cm}$ via same-BS feedback, yet having only one known physical BS and few converged virtual landmarks per BS limits its correction; Cross-FBP pools multi-directional constraints from both physical BSs and their converged virtual landmarks for sharper extrinsic agent messages, jointly improving DA and landmark updates and birth to reach $7.95\,\text{cm}$.

For $J = 2$ mapping and convergence (Fig.~\ref{fig:framewise_mospa}), new 1-D TOA landmarks start from wide annular priors and contract gradually as multi-step motion accumulates parallax (inset: $n \in [1, 60]$). Unlike BP-SLAM using only the predicted agent distribution, Intra-FBP and Cross-FBP perform landmark updates and birth in \eqref{eq:legacy_update_msg} and \eqref{eq:new_update_msg} with extrinsic-refined agent distributions, speeding initial convergence and lowering steady-state errors to cut mean MOSPA from $1.435\,\text{m}$ to $1.216\,\text{m}$ and $1.068\,\text{m}$.

To test convergence gating under 1-D observations, we run ungated Cross-FBP at $J = 2$. Despite zero divergence, unstable feedback from unconverged annular landmarks in early and maneuvering steps causes polarization: against the non-diverged BP-SLAM mean ($12.23\,\text{cm}$), $80\%$ ($40/50$) of runs drop by $3.11\,\text{cm}$ on average (best $7.09\,\text{cm}$), while $20\%$ ($10/50$) degrade by $2.28\,\text{cm}$ on average (worst $19.86\,\text{cm}$), giving a $10.20\,\text{cm}$ mean RMSE and $2.70\,\text{cm}$ standard deviation. Gating blocks unstable feedback while letting unconverged landmarks contract rapidly under converged-landmark feedback: all $50$ runs beat $12.23\,\text{cm}$ by $4.28\,\text{cm}$ on average (worst $10.52\,\text{cm}$), cutting the standard deviation to $0.86\,\text{cm}$ and mean MOSPA from $1.220$ to $1.068\,\text{m}$.

Across $J \in \{2, 3, 4\}$ (Fig.~\ref{fig:cdf} and Table~\ref{tab:multibs}), larger $J$ strengthens cross-BS constraints at $\mathbf{x}_n$, accelerating 1-D feature convergence and shifting the error CDFs leftward: Cross-FBP lowers position RMSE by $35.0\%$--$40.2\%$ over BP-SLAM ($23.6\%$--$31.4\%$ over Intra-FBP) and mean MOSPA by $23.4\%$--$25.7\%$. Single-core per-step runtime at $L = 2$ is about $2.3\times$ BP-SLAM and scales nearly linearly with $J$, matching complexity analysis; in the simulated scenarios, no noticeable gain was observed for $L > 2$.

\section{Conclusion}
\label{sec:conclusion}

To address limited DA and landmark update and birth accuracy under unidirectional scheduling in 1-D multipath SLAM, we proposed a gated cross-BS extrinsic feedback message passing algorithm. Pooling multi-BS spatial constraints at the central agent node to feed back extrinsic messages jointly improves DA and landmark updates and birth, while convergence gating truncates unstable feedback from unconverged features. Multi-BS Monte Carlo simulations show substantial localization and mapping error reductions while keeping linear complexity in BS and particle counts.

\end{document}